\documentclass[aps,prb,reprint,superscriptaddress, floatfix,longbibliography]{revtex4-2} 
\setcitestyle{super}

\usepackage{comment}
\usepackage[]{graphicx}
\usepackage{dcolumn}%
\usepackage{bm}%
\usepackage{float}%
\usepackage[utf8]{inputenc}
\usepackage{amsmath} 
\usepackage{multirow}
\usepackage{placeins}
\usepackage[english]{babel}
\addto\captionsenglish{}

\let\baraccent=\= 

\begin{document}

\noindent \title{Twisted Bilayer Graphene Hot-Electron Dynamics Near the Magic Angle}

\setlength\parindent{24pt}

\author{Spencer G. Thorp}
\affiliation{Department of Physics, Oregon State University, Corvallis, OR, 97331-6507, USA }

\author{Safayet Ahmed}
\affiliation{Department of Physics, Oregon State University, Corvallis, OR, 97331-6507, USA }

\author{Yuechen Wang}
\affiliation{Center for Nanochemistry, Beijing Science and Engineering Center for Nanocarbons, Beijing National Laboratory for Molecular Sciences, College of Chemistry and Molecular Engineering, Peking University, 100871, Beijing, China}

\author{Luzhao Sun}
\affiliation{Beijing Graphene Institute, Beijing, 100095, China}

\author{Albrecht Jander}
\affiliation {School of Electrical Engineering and Computer Science, Oregon State University, Corvallis, OR, 97331-5501, USA}

\author{Matt W. Graham}
\email[Corresponding author: ]{graham@physics.oregonstate.edu}
\affiliation{Department of Physics, Oregon State University, Corvallis, OR, 97331-6507, USA }



\keywords{twisted bilayer graphene, moiré length, transient absorption }

\begin{abstract}
\indent	
\\
Hot-electron cooling in twisted bilayer graphene (TBG) undergoes a pronounced crossover as the twist angle decreases below $\sim$2.5$^\circ$ toward the 1.1$^\circ$ magic angle.   In this regime, the lowest-energy photonic resonance shifts from the M-point saddle point to emerging gapped moiré bands centered at the $\Gamma$-point of the moiré superlattice.  Resonantly probing hot carriers excited in the moiré band reveals a $\sim$200 fs relaxation bottleneck, with thermalization dominated by interzone scattering. Mid-IR transient absorption (TA) microscopy visualizes the dynamic evolution of TBG with small twist angles (1.5$^\circ$-1.6$^\circ$) and large areas (30-150 $\mu$m wide), showing a uniform $\sim$4-5-fold enhancement in TA response over the surrounding monolayer graphene.   Electrostatic gating further enhances the TA response by a factor of 2–3 as the moiré filling factor increases from $\nu$ = 0 to 4. This strong hot-electron modulation in small-angle TBG response highlights its potential as a gate-switchable, angle-tunable photonic material. 
\end{abstract}
\maketitle 


Stacking two graphene sheets at a small twist angle, $\theta$, creates a periodic alignment and misalignment between the two hexagonal lattices, forming an extended moiré superlattice of length $L_M \propto (\sin(\theta/2))^{-1}$.\cite{Zhang2021TwistStructure} For twist angles below $\sim 2^\circ$, the moiré wavelength increases rapidly, transforming the band structure by opening up low-lying gapped regions (moiré bands) where hot carriers may accumulate.\cite{Tarnopolsky2019OriginGraphene} Near the $\theta\cong1.1^\circ$ magic angle (MA), twisted bilayer graphene (TBG) is a celebrated quantum material that can yield both a superconducting phase along the moiré zone edges and an insulating phase near the $\Gamma$-point superlattice zone center.\cite{Park2021TunableGraphene,Cao2018,Yankowitz2019TuningGraphene,Stepanov2020, Oh2021EvidenceGraphene,Serlin2020,Balents2020,Andrei2020}  Underlying these tunable quantum phase transitions are modified kinetic electronic cooling rates near the moiré zone edges and the $\Gamma$-point.  These low-energy electronic resonances within the band structure of the low-angle TBG have yet to be selectively probed to resolve the contrasting electronic relaxation rates. 

The multitude of quantum effects realized are primarily observed through the electrical conductivity of low-angle TBG devices, but strong device photocurrent responses are also reported.\cite{Polshyn2019,Hesp2021Nano-imagingGraphene,Li2026} Emerging potential photonic applications for low-twist-angle TBG now include faster terahertz detection and bolometers, all showing enhanced responses related to electronic resonances in the underlying moiré lattice.\cite{Elesin2026,Li2026,Shilov2026}  More fundamental studies have further resolved low-angle TBG photocurrent spectra,\cite{Li2024} and measured the non-resonant time-correlated photocurrent response kinetics.\cite{Mehew2024} Here, we use spatially, spectrally, and temporally resolved transient absorption (TA) microscopy to resonantly probe non-equilibrium hot carriers as they thermalize to the gapped moiré band region of low-angle TBG.  Such ultrafast carrier relaxation processes and rates fundamentally drive a multitude of quantum phase transitions realized in low-angle TBG systems and devices.

 For small twist angles, Fig. 1a illustrates the lowest-energy bands of a $\theta=1.6^\circ$ coupled bilayer graphene system solved using the Bistritzer-MacDonald model and plotted along the moiré supercell $k$-space walk shown.\cite{Bistritzer2011}  Multiple avoided-crossing regions emerge where hot carriers may accumulate near the M-point and $\Gamma$-point moiré bands. For MA TBG, the \textit{dashed lines} in Fig. 1a illustrate the collapse of the central bands, yielding a nearly flat-band structure where the Fermi velocity vanishes.  Such states are associated with an electronically tunable Mott insulating phase that can become superconducting by tuning the Fermi energy from the gapped insulating moiré bands near the $\Gamma$-point to the flat-band region.\cite{Cao2018,Zhou2021SuperconductivityGraphene,Yin2015} At a slightly higher twist angle of $\theta=1.6^\circ$, Fig. 1a shows that the $\Gamma$-point region retains the same gapped band structure as MA TBG, but the flattened bands are replaced by graphene Dirac cones at the K/K' points expected for large twist angles. Optical transitions labeled $\Gamma_{res}$ (red arrows) in Fig. 1a agree with simulated spectra using the Kubo transient optical conductivity model (see Supporting Information), suggesting the strongest resonant TA peak occurs near the moiré bands adjacent to the $\Gamma$-point.

 \begin{figure*}[htbp]
    \centering
    \includegraphics[width=\textwidth]{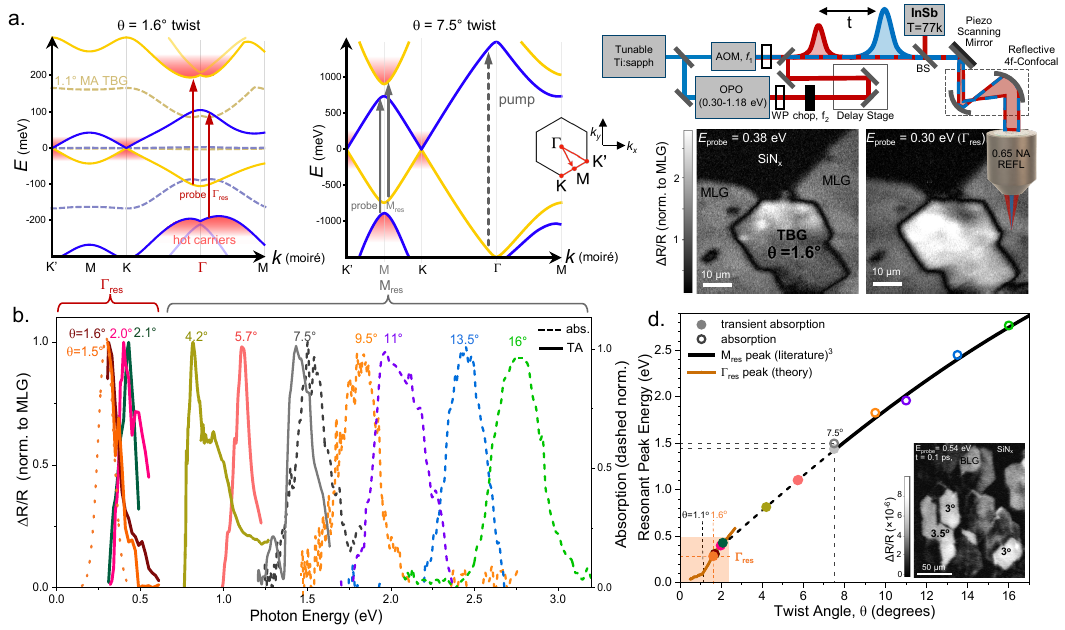}
    \caption{\textbf{(a) } Band diagrams illustrate the dominant hot-electron population probed using TA microscopy, changing from $\Gamma_{res}$ at $\theta=1.5^{\circ}$ to $M_{res}$ for $\theta=7.5^{\circ}$ TBG. \textbf{(b)} Background-subtracted, normalized absorption (\textit{dashed lines}) and TA spectrum (\textit{solid lines}) from TBG regions are used to identify their $\theta =1.5^{\circ}-16^{\circ}$ twist angles by their $\Gamma_{res}$ or $M_{res}$ peak resonance energies. \textbf{(c)} Overview of the TA microscopy approach using all-reflective optics in 4\textit{f}-confocal scanning geometry. Resulting TA microscopy maps show the $1.6^{\circ}$ region is strongly enhanced for the $\Gamma_{res}$ 0.30 eV probe energy.   \textbf{(d)} Experimental absorption (\textit{open circles}) and TA (\textit{closed circles}) resonant peak energies suggest corresponding twist angles by extrapolating the $M_{res}$ literature relationship (\textit{black dashed line}).\cite{havener2014van}  In the shaded region, $\Gamma_{res}$ dominates; the twist angle follows the simulated Kubo TA spectrum peak (\textit{orange line}) with parameters matched to experiment.    (\textit{inset}) Example TA map to identify low-angle TBG. 
    } 
    \label{fig:1}
\end{figure*}

 For larger TBG twist angles like $\theta=7.5^\circ$ in Fig. 1a, the lowest avoided-crossing region instead yields twist-angle-dependent van Hove singularity (vHs) transitions labeled $M_{res}$ (gray arrows).\cite{Moon2013OpticalGraphene}  These M-saddle-point resonances result from interlayer hybridization between the momentum-displaced graphene Dirac cones, have strong excitonic corrections, and have been extensively studied by absorption and TA methods.\cite{havener2014van,Park2021TunableGraphene,Patel2015TunableExcitons, Patel2019StackingGraphene}  In Fig. 1b (\textit{dashed lines}), absorptive hyperspectral imaging identifies TBG with $\theta=7.5^\circ$ to $16^\circ$ by subtracting the Bernal-stacked bilayer graphene (BLG) background from the linear absorption spectra. The resonance energy of each peak, $M_{res}$, is plotted in Fig. 1d.  Twist angles are assigned by the literature-established absorption resonance-energy dependence, $E_{peak}(\theta)=A\tanh{(B\theta)}$, where $A$ and $B$ are experimentally determined constants in Havener \textit{et al}.\cite{havener2014van,havener2013hyperspectral}  Unless specified, all TBG samples have been transferred to a silicon nitride (SiN$_x$) window to minimize surface interactions and enable direct twist angle confirmation by dark-field TEM.  
 
 For TBG twist angles where $\theta \leq 7.5^\circ$, the solid lines in Fig. 1b  correspond to the lowest-energy TA spectra at 0.1 ps delay time. Noting that the 7.5$^\circ$ TBG linear absorption at 1.47 eV and TA resonance at 1.49 eV are nearly identical, the dashed black line in Fig. 1d gives the extrapolated smaller-twist-angle assignments.  The shaded region below $\sim$$2.5^\circ$ roughly corresponds to regions where the lowest-energy TBG avoided crossing lies near the $\Gamma$-point instead of the $M$-point. Accordingly, the Bistritzer-MacDonald continuum model and simulated Kubo transient optical conductivity spectra show that the $\Gamma_{res}$ transition scales more steeply with $\theta$.\cite{Bistritzer2009,Caldern2025} Hence, the $\theta < 2.5^\circ$ twist angles are first assigned from this simulated prediction (\textit{orange line}) after adjusting the Fermi velocity to interlayer coupling parameter ratio to match our best geometric grain alignment angle (See Supporting Information S5).\cite{Li2024}

Fig. 1c,d show TA microscopy maps of transient reflectivity ($\Delta R(t)/R$ at 0.1 ps) that use the tunable probe energy to identify the labeled twisted regions by their resonant amplitude.  The TA maps in Fig. 1c show a 1.6$^\circ$ overlap of two nearly monocrystalline graphene regions that has a stronger hot-carrier response at $E_{probe}=\Gamma_{res}=0.30$ eV than the above-resonant 0.38 eV case. These TA maps are near-diffraction-limited and employ a 0.30-0.60 eV tunable IR-probe pulse via a custom all-reflective 4\textit{f} geometry illustrated in Fig. 1c  (See Methods section).   Low-angle TBG TA spectra in Figs. 1b and 2a are acquired by incrementing the TA map probe energy to create a spectrally resolved movie at 0.1 ps delay time (see Supporting Information Movie M1). To minimize spectral noise from spatially localized intensity variations, each map in the spectral sequence is self-normalized to its local spatial average monolayer graphene (MLG) response before computing a spatial average over the twist region of interest. 

Fig. 2a shows more detailed TA spectra for 1.5$^\circ$ (blue) and 2.0$^\circ$ (orange) TBG. The primary lowest-energy spectral peak resonance is labeled $\Gamma_{res}$, and a secondary peak, $\Gamma_{2res}$, is offset by $\sim80$ meV gap energy to match the second moiré band resonance shown in the inset. The resulting fitted spectral widths and energies are similar to those of the low-angle TBG spectra obtained by Li \textit{et al.} using the Fourier-transform photocurrent response of low-angle TBG devices.\cite{Li2024}   Fig. 2b shows a TA spatial map and the corresponding time-dependent intensity line-profiles obtained by integrating over the yellow-shaded scale bar. The resonantly probed 2.5$^\circ$ twist-angle TBG region shows a $\sim$$5\times$ spatial signal enhancement over the neighboring MLG regions. Time-resolved profiles across several sample regions further image the roughly uniform spatial decay of the hot carrier population probed at $\Gamma_{res}$. A near-MA region is also inferred from its impulsive relaxation kinetics, which match an excited-state absorption (ESA) in a TBG band structure for $\theta\cong$1-1.2$^\circ$.    
\par 

\begin{figure}[htbp]
    \centering
    \includegraphics[width=3 in.]{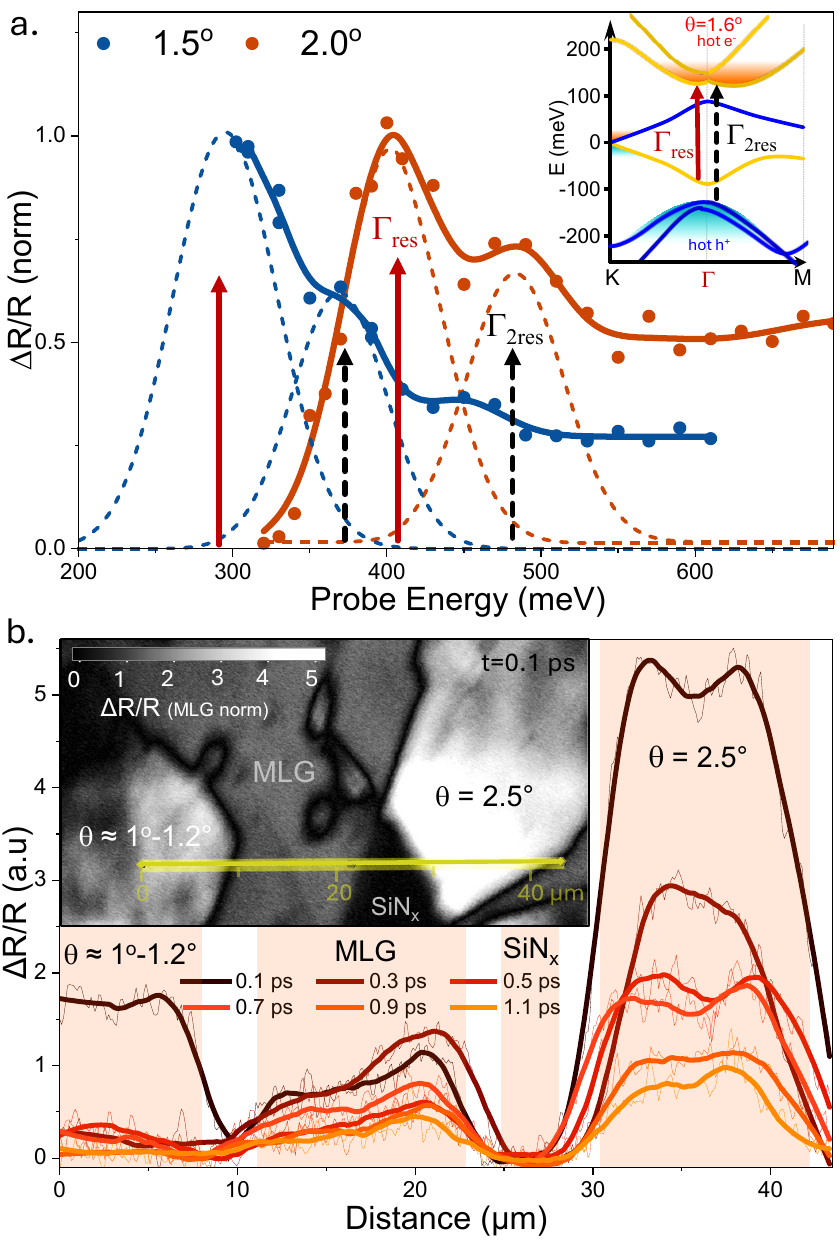}
    \caption{\textbf{ (a)} TA spectra of $\theta=1.5^\circ$ and $\theta=2.0^\circ$ TBG convolved fits each show two Gaussian peaks corresponding to the primary (red arrows, $\Gamma_{res}$) and secondary (black dashed arrows, $\Gamma_{2res}$) resonant transitions to the gapped moiré bands where hot carriers may thermalize (\textit{inset}). \textbf{(b)} Time-resolved spatial intensity line profiles taken at the yellow scale bar of the TA map in the \textit{inset} show that $\theta=1^\circ$-$1.2^\circ$ TBG, MLG, and the resonantly probed 2.5$^\circ$ TBG domains each relax at different kinetic rates.
    } 
    \label{fig:2}
\end{figure}

\begin{figure*}[htbp]
    \centering
    \includegraphics[width=\textwidth]{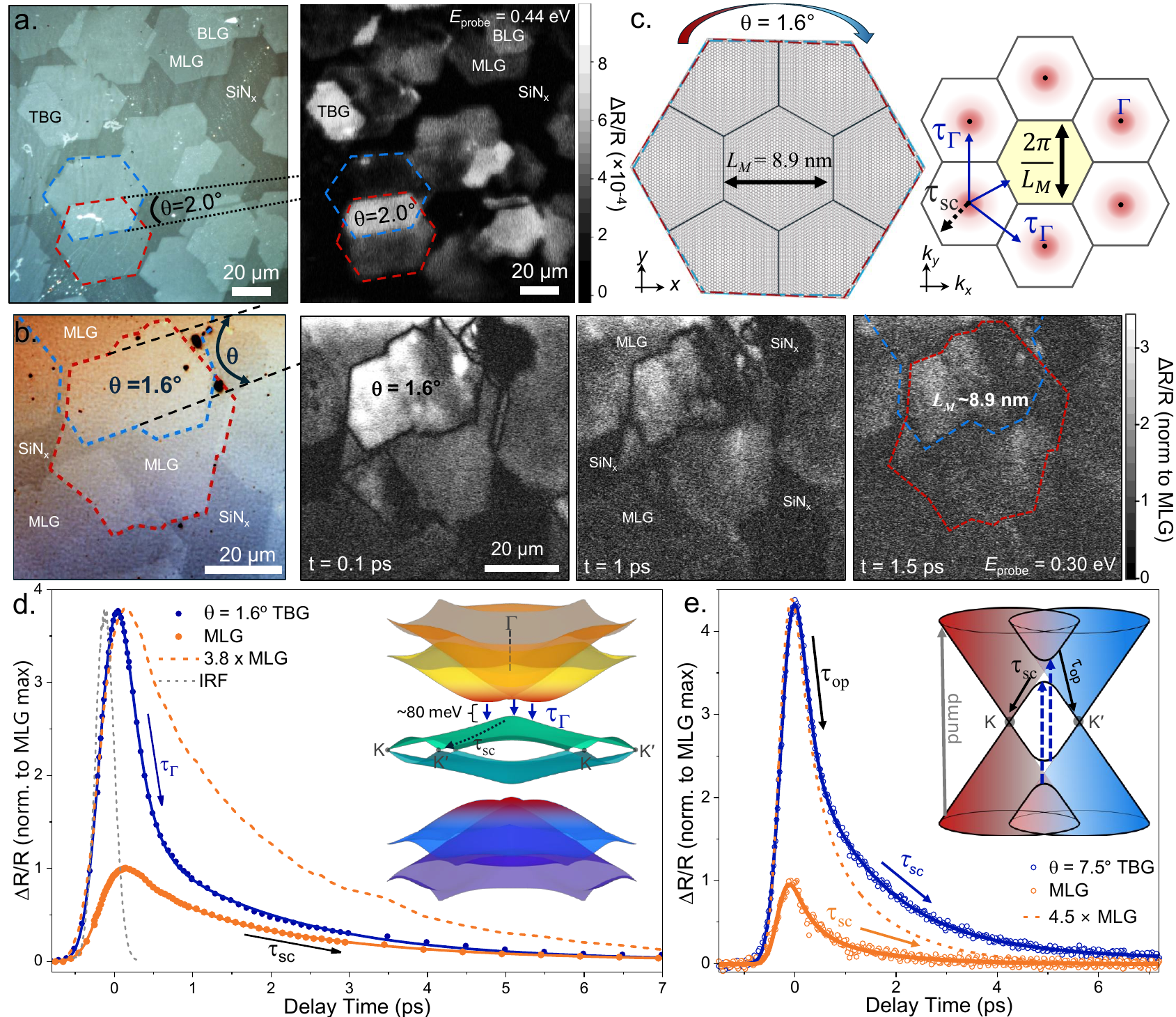}
    \caption{  \textbf{(a)} Optical microscopy image of TBG showing a hexagonal-alignment stacking angle offset of $2.0^\circ\pm0.2^\circ$. Accordingly, the corresponding TA microscopy map shows that the 2.0$^\circ$ TBG region is resonantly enhanced at the expected 0.44 eV probe energy. \textbf{(b)}  Optical image identifies a $\theta=1.6^{\circ}$ region by the same hexagonal-alignment method. Corresponding movie frames of ultrafast hot-electron relaxation within the 0.30 eV probe-energy window show an amplified, accelerated decay. \textbf{(c)} Hot carriers in $1.6^\circ$ TBG are delocalized over larger 8.9 nm moiré cells. The increased localization in $k$-space ($2\pi/L_M$) makes inter-zone scattering a dominant relaxation route with an effective rate, $\tau^{-1}_{\Gamma}$.\cite{Mehew2024}  \textbf{(d)} TA kinetics show a 3.8$\times$ enhanced signal from 1.6$^{\circ}$ TBG relative to monolayer, suggesting that electron thermalization is limited by the $\tau_{\Gamma}=$ 0.19 ps component. (\textit{inset}) Transient hot carriers (red shading) are depicted as relaxing from the moiré potential wells near the $\Gamma$-point of the TBG band structure. \textbf{(e)} The kinetics of 7.5$^{\circ}$ TBG are $\sim$4.5$\times$ enhanced when probed resonantly at 1.4 eV, and show longer lifetimes than neighboring MLG. (\textit{inset}) Hybridized interlayer Dirac cone overlap showing allowed $M_{res}$ probe transitions. 
    }  
    \label{fig:3}
\end{figure*}

\par
 Both the optical image and matching TA map in Fig. 3a independently confirm our earlier TBG angle assignments by aligning the hexagonal graphene growth edges of overlapping symmetric grain orientations according to the Sun \textit{et al.} method.\cite{Sun2021} Specifically, the dashed black lines in Fig. 3a,b measure the relative angle difference between the corresponding parallel, or armchair, grain boundaries of overlapping hexagonal crystals, yielding twist angles of $2.0^\circ\pm0.2^\circ$ and $1.5^\circ\pm0.2^\circ$, rspectively. The geometric twist angles agree with the prior twist angles assigned by the TA $\Gamma_{res}$ peak energies of 0.41 eV (2.0$^\circ$) and 0.28 eV (1.6$^o$). 
 
 Fig. 3b plots the hot-carrier evolution from $t=0.1$ to 5 ps using sequential TA maps for a 0.30 eV probe energy resonant with 1.6$^\circ$ TBG (see  Supporting Information Movie M2 and M3).   At 0.1 ps, the TBG region has a strongly enhanced hot-carrier response relative to the surrounding MLG, which becomes nearly commensurate by 1.5 ps. This 1.6$^\circ$ TBG region has a large, $L_M\cong 8.9$ nm wide, moiré unit cell shown in Fig. 3c alongside its corresponding small ($2\pi/L_M$) reciprocal lattice cell. Accordingly, interlayer-excited carriers can be highly localized in moiré $k$-space, suggesting our resonant 0.30 eV probe energy preferentially measures hot carriers that relax by inter-zone phonon scattering near the zone-center $\Gamma$-point.  Recent photocurrent measurements on low-angle TBG by Mehew \textit{et al.} show that analogous umklapp scattering (cf., blue arrows showing inter-zone phonon scattering in Fig. 3c) enables hot-carrier relaxation from these gapped moiré bands.\cite{Mehew2024,Sato2025,Shi2025} 


Fig. 3d plots the relaxation kinetics of the 1.6$^\circ$ TBG region (blue line) resonantly probed at $E_{probe}=\Gamma_{res}=0.30$ eV. This TA hot-carrier response is $3.8 \times$ larger than that in monolayer graphene (MLG, orange line), suggesting that the conventionally fast graphene (sub-15 fs) electron thermalization timescales are modified by hot carriers relaxing into the graphene $\Gamma$-point valleys.\cite{Winnerl2013a}  Using the kinetic model (See Supporting Information) to justify a least-squares deconvolution exponential fitting, the resonantly probed TBG relaxation rates contain a faster initial timescale of $\tau_{\Gamma}=$0.19 ps, compared to the essentially monoexponential relaxation kinetics of the neighboring MLG with $\tau_{sc}$=2.1 ps. This longer 'graphene-like' supercollision lifetime conventionally forms the second relaxation time of $\tau_{sc}$=1.9 ps in TBG, suggesting it originates from the Fermi-Dirac tails of thermalized hot carriers relaxing by acoustic phonon emission and lattice disorder.\cite{Song2012} The inset of Fig. 3d shows the 3D band surface of the earlier $\theta =1.6^\circ$ TBG band structure from Fig 1a, and illustrates the separations of the central moiré bands from the higher- and lower-lying valence and conduction bands. \cite{Bistritzer2011, Li2024} The region near the $\Gamma$-center forms classic "Mexican-hat" dispersions characterized by an approximately annular band extremum where hot carriers may accumulate (Fig. 3d, red shading). The plotted $\sim80$ meV gap in moiré bands prevents conventional intraband relaxation, and instead relaxation proceeds by phonon-mediated interband transitions at rate $\tau^{-1}_{\Gamma}$ (blue arrow). Consequently, a modified relaxation process with a 3.8$\times$ amplitude and a new lifetime $\tau_{\Gamma}\cong$ 0.2 ps emerges for hot carriers resonantly probed near the $\Gamma$-point of 1.6$^\circ$ TBG. 

For twist angles larger than $\sim 2.5^\circ$, the $M_{res}$ saddle point is instead the lowest-lying avoided crossing and exhibits distinct relaxation kinetics. In Fig. 3e, $\theta = 7.5^\circ$ TBG region is pumped above resonance at 1.6 eV and probed at $E_{probe}\cong M_{res}$=1.4 eV to show a $\sim$4.5$\times$ TA signal enhancement relative to MLG.  The initial lifetime extracted for TBG is 0.26 ps, and is nearly commensurate with the MLG initial lifetime of $\tau_{op}=$ 0.34 ps associated with cooling mediated by optical phonon processes.\cite{Kampfrath2005,Tse2009,Breusing2011,Low2012}  Also, unlike low-angle TBG, Fig. 3e kinetics give the $1.94$ ps lifetime that is considerably longer than the $\tau_{sc}=1.39$ ps supercollision relaxation of the neighboring monolayer graphene.  The large TA resonant signal enhancement here is attributed to delayed electronic thermalization near the M-point avoided crossing region on timescales beyond the instrument response.  Larger TA enhancements and longer lifetimes have been previously observed when $M_{res}$ is pumped resonantly to prepare shifted excitation attributed to bound excitons.\cite{liang2014strongly,Patel2015TunableExcitons}    
 \begin{figure*}[htbp]
    \centering
    \includegraphics[width=6 in.]{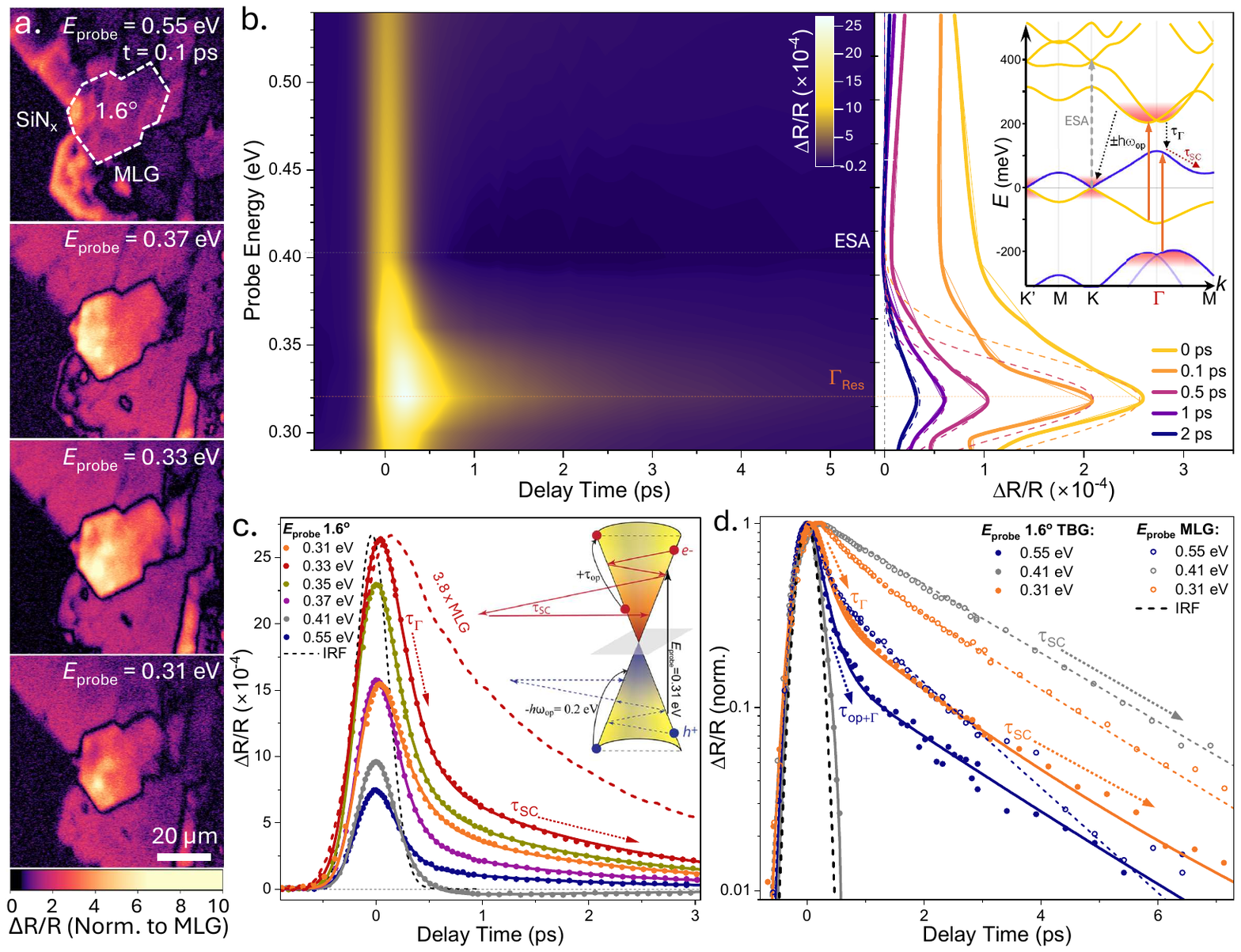}
    \caption{\textbf{ (a)} Sequential 0.1 ps TA microscopy maps for 0.30 to 0.55 eV probe, showing the maximal density of hot carriers within the $\theta=$1.6$^\circ$ TBG region at 0.32 eV. \textbf{(b)} Time-resolved TA spectra of 1.6$^\circ$ region with fitted TA spectra on right. (\textit{inset}) Band diagram highlighting allowed and suppressed optical probe transitions. \textbf{(c)} TA kinetics from 0.55 eV to 0.33 eV grow $3.6\times$ with probe energy. (\textit{inset}) Illustration showing that optical phonon cooling kinetics are suppressed for IR probes where $E_{probe} < 2\hbar \omega_{op}\cong0.4$ eV, and acoustic phonon supercollisions ($\tau_{sc}$) are the relaxation bottleneck processes. \textbf{(d)} Normalized kinetics comparison of 1.6$^\circ$ TBG (\textit{closed circles}) to neighboring MLG (\textit{open circles}) shows the emergence of the accelerated $\tau_{\Gamma}$ component in addition to the otherwise matching longer $\tau_{sc}$ cooling timescales. 
    } 
    \label{fig:4}
\end{figure*}

Fig. 4a shows TA scan maps on a different sample of 1.6$^\circ$ TBG, analogous to snapshots of a probe energy-dependent movie from 0.30 eV to 0.55 eV at a t=0.1 ps delay time (see Supporting Information Movie M1 for analogous spectral dependence). This localized enhancement extends to the MLG boundary and peaks uniformly at 0.32 eV at the $\Gamma_{res}$ transition.  The colormap in Fig. 4b plots the TA spectral evolution of this 1.6$^\circ$ TBG, with the right panel showing select time slices of the decaying $\Gamma_{res}$ peak.  Interestingly, an excited-state absorption (ESA) feature evolves in the TA spectral response at 0.41 eV, where the negative signal at $\sim$0.7 ps corresponds to an excited-state absorption (ESA). The band diagram in the Fig. 4b inset illustrates the hot-carrier accumulation (red shading), and this 0.41 eV ESA of electrons near the $K/K^\prime$-points corresponds to an excited band with a spike in the density of states (DoS).


Fig. 4c plots the 1.6$^\circ$ TBG TA kinetics for probe energies ranging from 0.31 to 0.55 eV. The resonant probe TA enhancement at 0.32 eV is 3.6$\times$ the off-resonance TA response at 0.55 eV. At a probe energy of 0.41 eV, the TA signal drops below zero at $\sim$0.7 ps, which we attribute to a competing ESA process discussed earlier.  The inset of Fig. 4c shows MLG hot-carrier relaxation mechanisms on a single Dirac-cone cross-section by zooming in on the relevant processes for a 0.31 eV probe (black arrow). The red and blue arrows illustrate the disorder-assisted acoustic-phonon supercollision relaxation path taken by hot electrons, where intraband phonon scattering initially slows the relaxation of excited carriers.\cite{Song2013,Bradley2023} The curved black arrows show optical-phonon interactions that can exchange carriers via graphene's lowest-energy optical mode, the longitudinal G-band, with $\hbar \omega_{op}=0.2$ eV. Since in low-angle TBG $E_{probe} < 2\hbar \omega_{op}\cong 0.4$ eV, optical phonon-mediated cooling cannot efficiently relax hot carriers in the moiré bands (see insets of both Fig. 4b and c). Instead, hot-carrier relaxation in the moiré band proceeds via the longer $\tau_{\Gamma}$ interzone acoustic-phonon relaxation processes. 

Fig. 4d directly compares the TA kinetics of the 1.6$^\circ$ TBG region to its neighboring MLG response at $E_{probe}=$ 0.55, 0.41, and 0.31 eV.  When $E_{probe} = 0.55$ eV $ \gg \Gamma_{res}$, the 1.6$^\circ$ TBG region kinetics accelerate and increasingly resemble the strongly biexponential relaxation of MLG (blue circles).  In this regime, the fast relaxation in MLG is dominated by the hot optical phonon effect, as the probe energy now exceeds $2\times \hbar \omega_{op}$. At 0.55 eV, the TBG net kinetics appear accelerated, with a lifetime $\tau_{\Gamma/op}=0.17$ ps, suggesting sufficient energy for optical phonons to scatter hot carriers past the gapped region in low-angle TBG.  When $E_{probe}\leq$0.41 eV, the semi-log scale of Fig. 4d shows that MLG decay is nearly monoexponential, with an extracted $\tau_{sc} \cong$ 2.2 ps, corresponding to disorder-assisted supercollision relaxation. At all probe energies, the relaxation kinetics of the 1.6$^\circ$ TBG region are biexponential and faster than those of the neighboring MLG response.  As probe energy decreases from 0.55 to 0.31 eV, the longer relaxation lifetime increases from $\tau_{sc}=$ 1.5 to 2.2 ps for MLG. This closely matches the corresponding 1.5 to 1.9 ps increase for the $\theta = 1.6^\circ$ kinetics, allowing assignment to the same $\tau_{sc}$ relaxation of thermalized hot carriers near the Fermi energy.  Accordingly, the 0.31 to 0.35 eV fits in Fig. 4c-d show that low-angle TBG has a distinct $\Gamma_{res}$ hot-carrier lifetime of $\tau_{\Gamma}=$ 0.19 ps that dominates the photonic response at $\sim86$\% of the amplitude (see Table S1 in the Supporting Information for all fitting parameters).  

Lastly, the Fermi energy is tuned with an external applied electric field, on large-area 1.5$^\circ$ and 2.0$^\circ$ TBG regions prepared on a surface- and gate-contacted silicon wafer. Unlike electrical transport measurements, gate-voltage-resolved TA measures how an applied gate modulates the non-equilibrium hot-carrier population by varying the Fermi energy.\cite{Graham2013,Shi2014,Jensen2014,Frenzel2014,Tielrooij2013}  Each sample is pumped at 1.4 eV or 1.25 eV and probed near $\Gamma_{res}$ at 0.31 eV and 0.46 eV for the 1.5$^\circ$ and 2.0$^\circ$ TBG samples, respectively.  The TA microscopy maps in Fig. 5a reveal a strong modulation of the hot-carrier population localized to the 1.5$^\circ$ TBG region as the applied global back-gate is ramped from $V_g=-6$ V to 23 V at t=0.1 ps.  Fig. 5b plots the TA amplitude of MLG, BLG, and $\theta=1.5^\circ$ TBG as a function of gate voltage. For clarity, all curves are normalized to the charge neutrality point, where the Fermi energy is zero. While the TBG region shows a $\sim$2$\times$ enhancement relative to $E_{F}$ = 0, the BLG and MLG show only a $\sim$1.3$\times$ and $\sim$1.1$\times$ enhancement, respectively. The inset of Fig. 5b suggests that the corresponding normalized kinetics of the 1.5$^\circ$ TBG region are indistinguishable across the measured gate voltage at room temperature. The initial rapid decrease in hot carrier population is attributed to the $\Gamma$-point relaxation bottleneck, before transitioning to supercollision-dominated dynamics with $\tau_{sc}$ = 2.4 ps. 
\begin{figure*}[htbp]
    \centering
    \includegraphics[width=\textwidth]{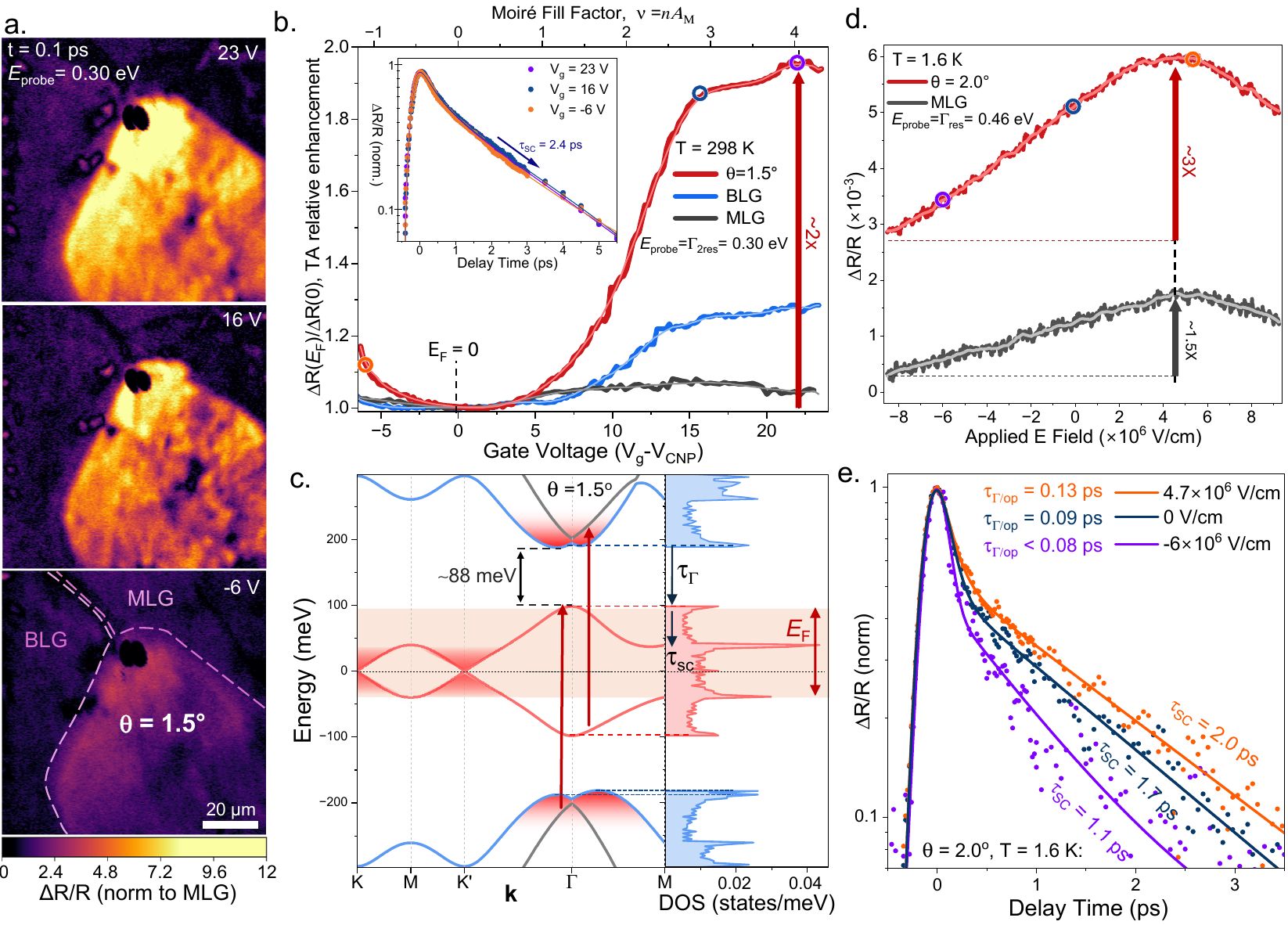}
    \caption{\textbf{(a)} TA microscopy maps show the applied gate strongly modulating the hot carrier population response across a large area $\theta=1.5^\circ$ TBG region.  \textbf{(b)} T = 298 K  gate-dependent hot carrier population is modulated by $2\times$ larger as seen by the 0.30 eV probe at the 1.5$^\circ$ TBG $\Gamma$-pt. (\textit{inset}) Normalized TBG kinetics with gate voltage.  \textbf{(c)} The $ \theta=1.5^\circ$ band structure and DoS highlight the range of Fermi-level modulation and the density distribution of probed hot carriers (red shading).  \textbf{ (d)} T = 1.6 K gate-dependent hot-carrier population is amplified 3$\times$ as seen by a 0.46 eV probe resonant with the 2.0$^\circ$ TBG at t=0.1 ps delay.  \textbf{(e)} At $\theta=2.0$$^{\circ}$, the resonantly probed TBG electronic relaxation increases as the applied gate modulates the effective Fermi energy.
    } 
    \label{fig:5}
\end{figure*}

 As the gate-induced Fermi level increases, the number of added electrons per moiré unit cell with area $A_M=\sqrt{3}L^2_M/2$ is given by its moiré fill factor, $\nu=C_g(V_g-V_{CNP})A_M$, where $C_g$ is the gate capacitance.\cite{Bennett2024} Fig. 5b shows that after a gate voltage of $\sim 21$ V relative to the neutrality point, we reach the maximum fill factor of $\nu=4$ for 1.5$^o$ TBG, where the measured hot-carrier population is also maximal. 


Fig. 5c shows a simulated band structure and density of states (DoS) for 1.5$^\circ$ TBG corresponding to the sample measured in Fig. 5a,b. The highlighted region shows where the Fermi energy is tuned during the gate-voltage sweep in Fig. 5b, illustrating that the applied gate voltage modulates access to the $\Gamma$-point-centered moiré bands. The accumulation of hot carriers available to the probe is shown in the $\Gamma$-point wells, along with arrows illustrating the optical probe transitions. The band calculation gives an effective bandgap of $\sim$88 meV between the moiré bands, suggesting hot carriers may not thermalize efficiently even at room temperature. 

Fig. 5d shows low-temperature (T = 1.6 K) TA amplitude for MLG and $\theta = 2.0^\circ$ TBG, measured continuously as a function of the externally applied E-field.  Compared with the $2\times$ increase of the 1.5$^\circ$ TBG region at 298 K, Fig. 5d shows that the hot-carrier TA response of the 2.0$^\circ$ TBG region at 1.6 K increases by $\sim$3$\times$ over the gate-accessible measured range. Fig. 5e shows the corresponding 2.0$^\circ$ TBG dynamics at 1.6 K.  As the applied field raises the Fermi energy, both extracted $\tau_{\Gamma/op}$ and $\tau_{sc}$ exponential decay times increase.  The corresponding gate-dependent kinetics for neighboring MLG in Supporting Information Fig. S5 show similar field-dependent slowing trends, suggesting that the gate-dependent lifetime modulation in Fig. 5e arises primarily from hot-carrier cooling near the Fermi energy rather than from moiré bands.\cite{Winnerl2013a,Graham2013TransientGraphene}  Note that the moiré band resonance in 2.0$^\circ$ TBG at 0.44 eV is larger than 2$\hbar \omega_{op}$, enabling more efficient G-band cooling by optical phonon emission. Accordingly, the fastest fitted time, $\tau_{\Gamma/op}\cong 0.08$ ps for 2.0$^\circ$ TBG, is accelerated $\sim$4$\times$ compared with $\tau_{\Gamma}$ of 1.5$^\circ$ TBG. 

Collectively, this ultrafast pump-probe microscopy study spatially, temporally, and spectrally resolves hot-carrier evolution on emergent gapped moiré bands in low-angle TBG. The moiré bands introduce a hot-carrier relaxation bottleneck that strongly enhances its resonant ultrafast optical response by a factor of 4-5 times. Absorption and TA spectra first map TBG twist angles based on the strongest resonant peak energy. Angles assigned against the theoretically simulated spectra closely match the geometric stacking angle observed directly from the geometric alignment of our large (30-150 $\mu$m) overlapping hexagonal growths. In TBG, Fig. 1 shows that below $\theta\cong$2.5$^\circ$, the non-equilibrium hot-carrier occupation and the lowest resonance fundamentally switch from the M-saddle point to the gapped moiré band near the $\Gamma$-point.  TA microscopy scanning maps spatially identify low-angle twisted regions by their $\sim$4-5$\times$ amplified hot-carrier response over neighboring MLG regions. 

For 1.5$^\circ$ to 1.6$^\circ$ TBG, the moiré bands have a $\sim$60-90 meV gap that forms a hot-carrier relaxation bottleneck, delaying electronic thermalization time ($\tau_{\Gamma}\cong0.2$ ps).  As our mapped twist angles in Fig. 1 decrease from $\theta= 7.5^\circ$ to $ 1.5^\circ$, the moiré lattice wavelength expands from 0.9 to 9.4 nm. The resulting moiré Brillouin zone k-space correspondingly shrinks, enabling enhanced interzone phonon-mediated processes to more efficiently relax carriers from the gapped moiré bands.\cite{Mehew2024,Chen2024} Unlike the nearly monoexponential relaxation of MLG, low-angle TBG probed near 0.3 eV shows biexponential relaxation due to delayed electron thermalization within the moiré bands. This implies contrasting relaxation mechanisms: interzone-phonon scattering near the $\Gamma$-point, and disorder-assisted cooling near the Fermi energy.
 
Suggestive of photonic device applications, the maximum observed applied-gate on/off TA response ratio is $\sim$10$\times$ larger for resonantly probed 1.5$^\circ$ TBG than in neighboring Bernal-stacked bilayer graphene.  As this applied gate modulates the TBG region sublattice fill-factor from $\nu=0$ to $4$, the $1.5^\circ$ TBG region TA response increases by $>$$2\times$ as the moiré bands populated with more hot carriers.   Moving forward, non-equilibrium hot carriers in low-angle TBG thermalize into moiré bands where the population is strongly modulated by both probe-energy detuning and the applied capacitive gate. Collectively, these results support low-angle TBG as a highly tunable photonic material with potential applications in high-sensitivity bolometry, quantum devices and sensing. 


\par

\FloatBarrier 


 \section{Sample Preparation}
 The large-area TBG samples used in this study are grown using an innovative direct-synthesis hetero-site nucleation technique, in which nearly pristine monocrystalline graphene sheets are grown at angles to each other on copper foil.\cite{Sun2021} Heterosite nucleation is accomplished by substrate preparation and an engineered gas-flow perturbation that initiates second-layer growth at a new nucleation site, with the displacement determined by the applied gas perturbation.  The TBG is then transferred by a non-destructive, polymer-free technique outlined in Zhang \textit{et al.}\cite{Zhang2017} to silicon nitride (SiN$_x$) TEM grids (SiMPore) to minimize TBG-substrate interactions and provide a background-free TA signal. Additional TBG samples are transferred to silicon wafers (with 90 nm SiO$_2$), connected by local cobalt wire leads, and subsequently back-gated to modulate the Fermi energy of the illuminated low-angle TBG region. Twist angle characterization employed (1) hyperspectral absorption imaging\cite{havener2013hyperspectral} for angles down to 7.5$^\circ$ using a tunable Xe arc lamp (Horiba Fluorlog) coupled to a microscope and EMCCD camera (PIMax4), (2) TA spectral microscopy (see below), and (3) hexagonal-growth angular alignments. 
 
 \section{Mid-IR Transient Absorption Microscopy}
 An all-reflective transient absorption (TA) microscope is constructed to probe low-angle TBG hot electrons resonantly in the mid-IR region.  A tunable $\sim$160 fs pulsed Ti:sapphire laser (Coherent Chameleon Ultra II) generates a pump beam that is externally modulated at $f_1=$500 Hz-5 MHz by a tunable acousto-optic modulator (AOM). The tunable (0.3 eV to 0.55 eV) mid-IR probe beam originates from an optical parametric oscillator (OPO, APE Compact idler beam) and is mechanically delayed with $<$10 fs equivalent step resolution. Tunable NIR pump and mid-IR beams are recombined collinearly by a mid-IR recombination beamsplitter (Thorlabs BSW511R) and coupled into the custom-built microscope with all-reflective optics.  The modified microscope frame (Olympus BX11) is laser-coupled by a piezo-scanning mirror (PI, tip/tilt) and a 4$f$-confocal geometry of off-axis parabolic mirrors that back-fill a high-NA reflective objective (Beck RefLX 52x 0.65 NA).  As shown in Fig. 1c, the mid-IR probe beam signal reflects off the TBG sample on a SiN$_x$ TEM grid substrate and is ultimately collected by a liquid nitrogen-cooled InSb photodiode (Judson J10D). A lock-in amplifier (Zurich Instruments HFLI) receives the TA signal and extracts the $\Delta$R signal using single-beam demodulation or dual-beam difference-frequency ($f_2-f_1$) demodulation by pump and secondary probe-beam demodulation (ThorLabs MC2000). 

A piezo-actuated scanning mirror before the 4$f$ confocal relay enables concomitant raster scanning of both the pump and probe beams across the sample surface. A point-by-point spatial map of excited carriers in the system, with near-diffraction-limited resolution, is then constructed from the TA signal amplitude at each point in the scan. By creating TA maps for successive time delays, a spatially and temporally resolved TA map image stack or "ultrafast movie" can be constructed (see Supporting Information).  Low-temperature (1.6K) TA mapping measurements were taken with a 10 kHz laser (Pharos, Light Conversion) using a NOPA pump, OPA probe configuration.  T =1.6 K TA microscopy is otherwise effectively identical to room-temperature TA microscopy measurements, except the sample is in a cryostat (Opticool, Quantum Design).

\medskip
\par
\textbf{Supporting Information and Movies} \par Details on sample growth and characterization, ultrafast transient absorption methods, theoretical models and analysis techniques including optical conductivity. TA microscopy movies showing hot-electron relaxation for $1.5^\circ$ and $1.6^\circ$ TBG. Spectrally resolved probe dependence TA movie showing resonant TA condition at $\Gamma_{res}$.
\medskip

\textbf{Acknowledgments} \par This work is supported by the Office of the Under Secretary of Defense for Research
and Engineering under Award No. FA9550-22-1-0276. Equipment for this award is partly supported by NSF Grant (DMR-1920368).

\textbf{Author Contribution}: S.T., S.A. and M.G. conceived the study. S.T. led all lab measurements, band structure, and DoS simulations. Y.W. and L.S. fabricated the samples. S.A. contributed low-temperature measurements. S.T. and M.G. performed data analysis, interpretation, and manuscript writing. M.G. supervised the project and secured funding. All authors discussed the results and commented on the manuscript.  
\medskip

\textbf{Data Availability Statement}: The data that support the findings of this study are available from the corresponding author upon request. 

\medskip


\bibliography{mybib.bib}   
\bibliographystyle{apsrev4-2}   

\providecommand{\url}[1]{\texttt{#1}}
\providecommand{\urlprefix}{URL }



\pagebreak

\end{document}